\documentclass[10pt,conference]{IEEEtran}
\IEEEoverridecommandlockouts

\usepackage{booktabs}
\usepackage{tabularx}
\usepackage{array}

\usepackage{cite}
\usepackage{amsmath,amssymb}
\usepackage{graphicx}
\usepackage{booktabs}
\usepackage{url}
\usepackage{xcolor}
\usepackage{comment}

\makeatletter
\newcommand{\linebreakand}{%
  \end{@IEEEauthorhalign}%
  \hfill\mbox{}\par
  \mbox{}\hfill\begin{@IEEEauthorhalign}%
}
\makeatother

\begin{document}

\title{Smaller Slices, Same Pie: Investigating Delivery Performance under a Four-Day Workweek}

\author{
\IEEEauthorblockN{1\textsuperscript{st} Daniel Schwarz}
\IEEEauthorblockA{
\textit{University of Applied Sciences}\\
\textit{and Arts Hannover}\\
Hannover, Germany
}
\and
\IEEEauthorblockN{2\textsuperscript{nd} Leon-Max Weiss}
\IEEEauthorblockA{
\textit{University of Applied Sciences}\\
\textit{and Arts Hannover}\\
Hannover, Germany
}
\and
\IEEEauthorblockN{3\textsuperscript{rd} Kevin Brammer}
\IEEEauthorblockA{
\textit{University of Applied Sciences}\\
\textit{and Arts Hannover}\\
Hannover, Germany
}

\linebreakand

\IEEEauthorblockN{4\textsuperscript{th} Max Leonhard}
\IEEEauthorblockA{
\textit{University of Applied Sciences}\\
\textit{and Arts Hannover}\\
Hannover, Germany
}
\and
\IEEEauthorblockN{5\textsuperscript{th} Darja \v{S}mite}
\IEEEauthorblockA{
\textit{Blekinge Institute of Technology}\\
Karlskrona, Sweden\\
darja.smite@bth.se
}
\and
\IEEEauthorblockN{6\textsuperscript{th} Michael Neumann}
\IEEEauthorblockA{
\textit{University of Applied Sciences}\\
\textit{and Arts Hannover}\\
Hannover, Germany\\
michael.neumann@hs-hannover.de
}
}


\maketitle

\begin{abstract}
\textit{Context:} Organizations introducing a four-day workweek (4DWW) need to know whether delivery performance holds, yet common indicators such as throughput and flow efficiency are sensitive to how work is decomposed, tracked, and staffed.
\textit{Problem:} Prior 4DWW studies in software engineering rest on short observation windows or perceived performance, leaving open whether early gains persist and whether they reflect genuine improvement or optimistic perceptions.
\textit{Results:} Sub-task throughput increased by 45\% in the short term and 25\% in the long term. However, these gains did not translate into higher story throughput. Instead, stories were divided into more sub-tasks, while median active time per sub-task decreased by 64\%. Although flow efficiency appeared to recover in the long term, this improvement disappeared when applying a consistent definition of work status across study phases and reversed when comparing stable teams. Mean lead time and work in progress remained largely unchanged, with no evidence of work shifting to evenings or weekends. Overall, the findings suggest sustained delivery rather than increased productivity. Despite reduced working hours, the organization maintained its delivery performance by redesigning workflows, temporarily shortening sprints, breaking work into smaller slices, and reducing meeting time.
\textit{Contributions:} (1) longitudinal evidence of how objective delivery performance evolves following the introduction of a 4DWW in agile software development; (2) evidence that changes in work-item granularity, workflow status definitions, or team composition can distort productivity indicators and create an illusion of performance gains; and (3) an account of reported workflow adaptations and perceived work intensification under reduced scheduled working time.
\end{abstract}

\begin{IEEEkeywords}
Four-day workweek, delivery performance, flow metrics, interrupted time series, mining software repositories, agile software development, case study
\end{IEEEkeywords}

\section{Introduction}
\label{sec:intro}



An organization that introduces a four-day workweek (4DWW) commits to a proposition: working time can be reduced without compromising output, while improving employee well-being. The proposition is what distinguishes the 4DWW from a simple reduction in capacity, and underpins its justification to shareholders, customers, and employees. Whether the proposition holds in practice is an empirical question. Although systematic reviews of the literature dealing with the 4DWW document a growing number of adoptions across industries \cite{Landwehr.2025}, the evidence remains limited in two important respects: most evaluations cover short periods and rely on perceived or self-reported productivity rather than objective performance measures \cite{Campbell.2023,Jahal.2024}. Similar limitations are evident in Software Engineering (SE), where the 4DWW model has been studied in agile teams (e.g., \cite{Topp.2022}). Existing studies describe adapted practices and positive perceptions through interviews and surveys \cite{Neumann.2025, Neumann.2026}, not through objective delivery data observed over time.

Objective performance measurement in software engineering presents its own challenges. Agile software organizations commonly track delivery performance through issue-tracking systems, using metrics such as throughput, lead time, work in progress (WIP), and flow efficiency \cite{Pham.2024,Sallin.2021}. Although these metrics provide observable measures of workflow performance, their interpretation depends on how work is organized and recorded. Throughput is sensitive to how work items are decomposed, while lead time and flow efficiency depend on how workflow states are defined and tracked. Changes in team composition can further affect comparisons over time. More broadly, productivity in SE is known to be multi-dimensional and its assessment depends on the measures and instruments used\cite{Forsgren.2021,Meyer.2014,Sadowski.2019}. 

These measurement challenges are particularly relevant when evaluating a 4DWW. Reducing working hours may prompt teams to redesign their workflows, for example by shortening iterations, dividing work into smaller items, or changing how progress is tracked. Therefore, an increase in recorded througput does not necessarily indicate an equivalent increase in delivered output. Distinguishing genuine performance improvements from changes in measurement therefore requires examining both delivery metrics and the organizational practices behind them. 

The above motivates two related questions: whether delivery performance changes following the introduction of a 4DWW persist over time, and to what extent observed changes reflect genuine performance improvements rather than changes in work organization and measurement.

We thus defined the following research questions:

\textit{\textbf{RQ 1: How does the introduction of a four-day workweek affect objective delivery performance in agile software development over short and long term?}}

\textit{\textbf{RQ 2: Which organizational and workflow mechanisms explain the observed performance patterns and their persistence over time?}}



We make three contributions. First, we provide longitudinal evidence of delivery performance before and after the introduction of a 4DWW in an agile software organization based on more than five years of objective workflow data. Second, we demonstrate empirically how changes in work-item granularity, workflow status definitions, and team composition can create apparent performance gains in count-based and flow-based metrics. We also show how these distortions can be identified through granularity controls, consistent status definitions, comparisons across projects associated with the same team, and supplementary checks of timestamp patterns in repository data. Third, we relate the quantitative patterns to participants' accounts of workflow redesign and perceived work intensification under reduced scheduled working time. 



\section{Background and Related Work}
\label{sec:related}

\subsection{Four-Day Workweek Models and Their Outcomes}
\label{sec:rw-4dww}
Four-day workweek models differ in working hours, off-day allocation, salary, holiday policy, implementation approaches, and employee participation~\cite{Landwehr.2025}. A fundamental distinction concerns whether weekly working hours are reduced or only compressed into four longer workdays. Consequently, evidence from compressed workweeks cannot be assumed to transfer to reduced-hour arrangements. For example, a meta-analysis of compressed workweek interventions found positive effects on supervisor-rated performance and job satisfaction, but not on objective productivity~\cite{Baltes.1999}.

Research on the 4DWW models has reported promising employee outcomes, including job satisfaction, well-being, and retention, while evidence on organizational performance remains mixed~\cite{Campbell.2023,Jahal.2024}. A major limitation is the relatively short observation period of most evaluations, which typically measure outcomes within months of transition~\cite{Jahal.2024}. For example, Fan et al.~\cite{Fan.2025} analyzed a pre- and post-trial survey of 2{,}896 employees across 141 organizations participating in a six-months 4DWW trial. They found improvements in burnout, job satisfaction and health. However, these outcomes were self-reported, and participating organizations had already reorganized their work practices in preparation for the trial. The study therefore provides important evidence of employee outcomes but does not establish whether objective delivery performance can be maintained over longer periods. 

Research suggests that introducing a 4DWW involves more than reducing scheduled working hours. Organizations frequently redesign workflows, coordination practices, and management routines to accommodate the shorter working week. Research on compressed schedules associates successful implementation with managerial support and changes to work organization~\cite{Munyon.2023}, while also showing that formal 4DWW policies may differ from employees' lived experiences depending on organizational culture~\cite{Cruz.2026}. This means that performance implications cannot be studied in isolation and require examining output changes together with organizational adaptations.

\subsection{The Four-Day Workweek in Software Engineering}
\label{sec:bg-se}
The implications of reduced working hours are particularly interesting in agile software development, where delivery depends on individual work and continuous coordination among team members. Agile teams typically rely on time-boxed, synchronous practices such as iteration planning, daily standups, reviews, and retrospectives. Removing a working day therefore limits the time available for these activities~\cite{Topp.2022,Landwehr.2025}. 

Empirical evidence from software teams remains limited. Existing studies primarily describe employee experiences and changes in work practices rather than objectively measured delivery outcomes. Topp et al.~\cite{Topp.2022} studied a software organization shortly after introducing a 4DWW, reporting perceived changes in collaboration, coordination, and productivity at a single point in time. Neumann et al.~\cite{Neumann.2025} investigated compressed workweeks identifying perceived gains in concentration alongside changes in stress levels. However, because weekly working hours remained unchanged, these findings do not directly address the implications of reducing available working time. 

Longer-term evidence is provided by Neumann and \v{S}mite~\cite{Neumann.2026}, who examined the evolution of a reduced-hour  4DWW over four years. Their interview study describes a progression from introduction and adaptation to institutionalization and survival testing. The authors report redesigned coordination, shortened meetings, a temporary switch to one-week iterations and voluntary protective adaptions including occasional longer working days, to sustain the arrangement under changing organizational conditions.  


In summary, these studies indicate that software teams respond to shorter working weeks by changing how they organize and coordinate their work. However, they provide limited evidence of how such changes affect objectively measured delivery performance, particularly over longer periods. To the best of our knowledge, no prior study has evaluated the short- and long-term delivery performance of a reduced-hour 4DWW in software development using multiple years of issue-tracking and repository data. Such evidence is needed to determine whether delivery is sustained and whether observed performance gains persist beyond the initial adaptation period. 

\subsection{Measuring Delivery Performance in Software Engineering}
\label{sec:rw-measurement}
Evaluating the performance effects of a 4DWW requires careful consideration of what is measured. Software productivity is multidimensional and cannot be adequately represented by a single measure~\cite{Petersen.2011,Forsgren.2021}. Developers' perceptions of productivity, for example, reflect both completed tasks and the ability to work without interruptions~\cite{Meyer.2014}. The SPACE framework similarly argues that activity measures alone provide an incomplete picture of productivity~\cite{Forsgren.2021}. In this study, we thus distinguish the broader concept of software productivity from \textit{delivery performance}, which we define more narrowly as the rate and timing of work items moving through a team’s workflow. These measures do not directly establish business value, or quality of delivered work. 

Delivery performance is commonly assessed using flow metrics rooted in lean manufacturing and adopted in software engineering through approaches such as Kanban~\cite{Ahmad.2018}. For example, Sj{\o}berg et al.~\cite{Sjoberg.2012} analyzed lead times for more than 12{,}000 work items over three years when comparing Scrum and Kanban within one company. Common flow metrics include throughput, lead time, work in progress (WIP), and flow efficiency. Little's law relates average WIP, throughput, and lead time in a stable system~\cite{Little.1961}. However, interpreting these metrics requires consistent system boundaries and units of measurement. A work item represents whatever the team chooses to track, and changes in its granularity can alter recorded throughput and WIP without corresponding changes in delivered functionality. Similarly, changes in workflow status definitions can affect measured lead time and flow efficiency. Thus, even when flow metrics remain mathematically consistent, comparisons across periods may not represent equivalent changes in delivery performance.
 
Similar measurement challenges and limitations arise in software repository mining. Previous research documents classification errors~\cite{Herzig.2013} and biases introduced by changes to version histories~\cite{Bird.2009}. Commit timestamps used to estimate when developers work patterns~\cite{Claes.2018}, only capture commit-producing activity. In a study dealing with the effects of working from home,  Bao et al.~\cite{Bao.2022} found that builds, commits, and code reviews responded differently, so the verdict on the arrangement depended on the chosen metric. 

\begin{table*}[!t]
\caption{Study phases and concurrent events (361 week observations with weeks starting on Monday;ticket-level phase membership follows the stated calendar intervals)}
\label{tab:phases}
\centering
\footnotesize
\begin{tabular}{@{}l l c p{9.2cm}@{}}
\toprule
\textbf{Phase} & \textbf{Period} & \textbf{Weeks} & \textbf{Working time model and concurrent events} \\
\midrule
Pre & 1 Apr 2019 -- 29 Feb 2020 & 48 & 40\,h baseline; office-based; two-week sprints \\
Transition & 1 Mar 2020 -- 3 Jan 2021 & 44 & 36\,h (free Friday afternoon); pandemic onset; move to fully remote work; 4DWW announced (Jun 2020); held out as washout \\
Early Post (short term) & 4 Jan 2021 -- 1 Jan 2023 & 104 & 32h 4DWW as declared trial; pandemic restrictions until mid-2021; one-week sprints during 2021 until approximately spring 2022 (informant report); technology-leadership vacancy (Sep 2022 -- Jan 2023) \\
Late Post (long term) & 2 Jan 2023 -- 1 Mar 2026 & 165 & 32h 4DWW as standard; gradual uptake of generative Artificial Intelligence (GenAI) tools around 2023; second technology-leadership vacancy (Sep 2023 -- Apr 2024); reorganization (Jun 2024 -- Jan 2025) \\
\bottomrule
\end{tabular}
\end{table*}

These challenges are particularly relevant when an organizational intervention changes the workflow being measured. Performance indicators are often criticized for encouraging metric gaming, where actors optimize a measure at the expense of the underlying goal~\cite{Kerr.1975}. However, apparent performance gains can also arise unintentionally. Teams may divide work into smaller items, modify workflow statuses, or change team composition for operational reasons, altering the resulting metrics without equivalent changes in delivered output. A 4DWW may trigger precisely such adaptations as teams seek to maintain delivery with fewer working hours. Evaluating its performance effects therefore requires not only longitudinal data but also controls for changes in work-item granularity, workflow definitions, and team composition. 


\section{Research Methodology}
\label{sec:design}
\subsection{Research Design}
We conducted a longitudinal single-case study~\cite{Yin.2018}, following the guidelines of Runeson and H\"ost~\cite{Runeson.2009} for case study design, data collection, and reporting. The case concerns the introduction and continued operation of a 32-hour 4DWW at one site of a geographically distributed software development organization. Our unit of analysis is delivery performance at the selected site over time, examined before and after the introduction of the 4DWW. Although the development department is organized into two agile teams, we analyze their development records collectively rather than treating the teams as separate units of analysis.

According to Stol and Fitzgerald~\cite{Stol.2018}, our study qualifies as a field study that relies primarily on archival development data, complemented by a focus group workshop. Issue-tracking data from the workflow management system provide the primary evidence for examining delivery performance (RQ1), while repository data offer complementary evidence about development activity. Finally, the focus group workshop was conducted to contextualize the observed performance patterns and identify organizational and workflow adaptations that may explain them (RQ2). Table~\ref{tab:data} summarizes the observation windows and volumes of the three data sources. Our analysis was organized in three stages: examining changes in delivery performance, assessing their robustness to changes in measurement and organizational conditions, and investigating possible explanations through participant accounts. Due to space limitations we provide here a compressed expalantion of our applied research design. A more detailed description of our conducted study can be found in our research protocol~\cite{Schwarz.2026}. 

\subsection{Case Context}
\label{sec:context}
The case organization Pied Piper (anonymized) is an online-marketing company whose software development department operates across several geographical locations. Our study focuses on one site in Germany, where two agile software teams are responsible for a platform central to the company's business. Both teams plan and track work in Jira and use Git for version control. Before the introduction of the 4DWW, both followed Scrum with two-week iterations.

Pied Piper introduced the reduced-hour 4DWW gradually (see Table~\ref{tab:phases}), moving from a conventional 40-hour week to a 36-hour arrangement in March 2020, when Friday afternoons became free time. This transition coincided with the move to fully remote work during the COVID-19 pandemic. Management announced the 4DWW in June 2020, and the 32-hour arrangement started in January 2021 as a trial during which delivery and service Key Performance Indicators (KPIs) were monitored. The arrangement was subsequently adopted as the standard working-time model.

Employees retain their salary and can generally choose their non-working day individually, provided that teams coordinate coverage to maintain the availability of necessary functions and services throughout the working week. Since the pandemic, the teams have continued working in a remote-first arrangement.

The introduction of the 4DWW also coincided with changes in development practices. According to organizational accounts, both teams temporarily adopted one-week iterations during 2021 and returned to two-week iterations around spring 2022. These dates could not be established from the Jira exports, which contain no sprint attribute, and we therefore rely on participant reports (Section~\ref{sec:rq2}). The observation period also includes other organizational changes potentially affecting delivery performance. Table~\ref{tab:phases} summarizes the working-time arrangements, observation periods, and concurrent events.

We distinguish four phases (Table~\ref{tab:phases}): \textit{Pre}, \textit{Transition}, \textit{Early Post}, and \textit{Late Post}. The transition period is excluded from the main phase comparisons because it represents neither the original 40-hour arrangement nor the fully implemented 32-hour model. However, it is retained as a separate period in the interrupted time-series analysis.

\begin{table}[t]
\caption{Data sources, observation windows, and volume (raw / after cleaning)}
\label{tab:data}
\centering
\footnotesize
\setlength{\tabcolsep}{4pt}
\begin{tabular}{@{}lll@{}}
\toprule
Source and window & Unit & Volume \\
\midrule
Issue tracker, Apr 2019--Mar 2026 & weeks & 361 \\
 & stories / sub-tasks\textsuperscript{a} & 2,528 / 17,832 \\
Repositories, Dec 2017--Apr 2026 & commits & 12,122 / 10,913 \\
 & identities / repositories & 104 / 124 \\
Workshop, 28 Apr 2026 & participants & 8 \\
\bottomrule
\multicolumn{3}{@{}l}{\scriptsize \textsuperscript{a}Completed within the window.} \\
\end{tabular}
\end{table}

\subsection{Data Collection \& Analysis}
Here, we explain our data collection \& analysis separately per data source. 
\label{sec:design-data}
\label{sec:design-metrics}
\label{sec:analysis}
\paragraph{Issue-tracking data}
The primary dataset consists of five Jira exports covering development work recorded between April 2019 and March 2026. We grouped the exports into a common structure containing one record per work item, its type, creation and resolution dates, and the time spent in individual workflow statuses. The earliest completed tickets date to February 2019, but we excluded the initial period of tool use and began the analysis in April 2019. The resulting dataset covers 361 calendar weeks and includes 2,528 completed stories and 17,832 completed sub-tasks within the observation window.

The exports reflect changes in how the teams organized their Jira projects. During the Pre phase, the teams used separate projects (787 and 1,015 completed sub-tasks), whereas most work in Early Post (5,249 of 6,023) was recorded in one combined project. From late 2022, the teams again used separate projects (4,610 and 3,496). Although both teams are represented throughout the study, these changes prevent a consistent separation of their work across all phases. We therefore analyze aggregate development activity and use project-restricted comparisons to assess the sensitivity of selected findings to changes in project composition.

Table~\ref{tab:metrics} provides the definitions of the individual metrics. Because sprint length changed during the observation period, count-based measures were aggregated by calendar week (Monday to Sunday) rather than by iteration, ensuring a consistent time unit across phases. Our primary count-based measure is the number of completed sub-tasks per week, determined by resolution date. We focus on sub-tasks because they are the smallest work items consistently recorded by both teams throughout the observation period. However, sub-task counts are sensitive to changes in how work is decomposed. We therefore also examine story throughput and the monthly ratio of created sub-tasks to created stories. Because the exports contain no parent-child links, this ratio reflects aggregate work-item granularity rather than the number of sub-tasks belonging to an individual story. We also examined story points as a supporting indicator, while recognizing that changes in estimation practices, sprint cadence, and Jira projects limit their comparability across phases.

For the time-based measures, we grouped the workflow statuses into active, waiting, completed, and other categories using a common mapping across the Jira exports. Although several status labels were mapped to active work, only \emph{In Progress} was consistently present across all observation phases. The statuses \emph{In Review} and \emph{In Testing} appeared only in later records associated with one team, even though the organization indicated that the corresponding activities had previously been performed under other statuses. Consequently, the full status mapping may not represent equivalent categories of work across phases. We therefore computed an additional phase-consistent measure using only \emph{In Progress} as the active status. The eligibility rules in Table~\ref{tab:metrics} affect the population underlying the duration and flow-efficiency measures but not the throughput counts, which include all completed items.

\begin{table}[t]
\caption{Delivery performance metrics used in the study}
\label{tab:metrics}
\centering
\footnotesize
\begin{tabular}{@{}llp{4.2cm}@{}}
\toprule
Metric & Level & Definition \\
\midrule
\multicolumn{3}{@{}l}{\emph{Issue tracker: completed sub-tasks}} \\
Throughput & week & Sub-tasks resolved as \emph{Done}/\emph{Fixed} per calendar week, by resolution date \\
Lead time & sub-task & Creation to resolution; $0 <$ lead time $\leq 8{,}760$\,h \\
Active time & sub-task & Cumulative time in active statuses\textsuperscript{a}; items with active time $>0$ \\
Flow efficiency & sub-task & Active / (active + waiting) time; items with both $>0$ \\
Open sub-tasks (WIP)& week & Completed sub-tasks (as above) created and not yet resolved at week end \\
Story size & story & Median positive, non-missing story points of completed stories; Pre, Early Post, and Late Post; supporting indicator only \\
\midrule
\multicolumn{3}{@{}l}{\emph{Repository: all commits, burst days excluded}\textsuperscript{b}} \\
Off-hours share & commit & Commits 19:00--06:00 and on Sat/Sun (Europe/Berlin) \\
Off-day pattern & author-week & Weekday without commit in author-weeks with $\geq 3$ active weekdays \\
\bottomrule
\multicolumn{3}{@{}p{\columnwidth}@{}}{\scriptsize \textsuperscript{a}Full set: \emph{In Progress}, \emph{In Review}, \emph{In Testing} (the mapping also lists \emph{In Development}, \emph{In Analysis}, \emph{In Planning}, which carry no time on sub-tasks); phase-consistent set: \emph{In Progress}, the only active status used in every phase and export. \textsuperscript{b}Recomputed on commits referencing at least one normalized key present in the five Jira exports as a robustness check (Section~\ref{sec:results}).}
\end{tabular}
\end{table}

To address RQ1, we compared delivery performance during the Pre, Early Post, and Late Post phases. Weekly throughput measures were analyzed as time series, while ticket-level duration and flow measures were summarized using descriptive statistics. We examined changes in central tendency and distributions, distinguishing the initial period following the introduction of the 4DWW from the subsequent period in which the arrangement had become standard practice.

We complemented the phase comparisons with interrupted time-series (ITS) analysis to examine changes in throughput relative to the pre-intervention trend. The intervention was defined as the beginning of the 32-hour 4DWW in January 2021, while the preceding transition period was retained with a separate indicator. Because weekly observations may be serially correlated, inference used Newey--West standard errors with eight lags. We also examined sensitivity to alternative lag specifications and intervention breakpoints. Given the absence of a control group and the concurrent organizational changes, ITS estimates are interpreted as associations rather than isolated causal effects of the 4DWW.

We assessed whether apparent performance changes could be explained by changes in the organization or measurement of development work. For count-based measures, we compared sub-task throughput with story throughput and the sub-task/story ratio, and used an illustrative proportional re-slicing benchmark to assess whether shorter recorded active time per sub-task could be consistent with finer work-item decomposition. For flow efficiency, we compared the phase-consistent with the full status mapping and conducted restricted project comparisons using records associated with the team whose projects could be traced across the relevant phases. These comparisons reduce some sources of variation but do not establish constant team membership or equivalent work content. Because Jira status histories record elapsed calendar time rather than actual working hours, we additionally reconstructed alternative durations using specified business-hour windows and assumptions about the distribution of active work. These calculations were used to assess the dependence of the findings on time-accounting assumptions, not to estimate employees' actual working hours.

\paragraph{Repository data}
We collected Git repository traces spanning December 2017 to April 2026, comprising 12,122 commits associated with 104 author identities across 124 repositories. These data provide an independent perspective on the timing and distribution of development activity, particularly whether recorded activity shifted toward evenings, weekends, or other weekdays following the introduction of the 4DWW. Repository traces are not treated as direct measures of productivity. Commit counts depend on development and integration practices, including the use of squash merges, while timestamps capture only activities that result in commits. We therefore use repository data primarily to examine temporal activity patterns and to cross-check interpretations of issue-tracking results.

We excluded author-days characterized by unusually concentrated commit bursts, defined as days on which at least half of the intervals between consecutive commits were shorter than one minute. This removed approximately 10\% of commits and reduced the influence of automated or bulk activity. We then examined commit timing by weekday and time of day, using the Europe/Berlin time zone. As a robustness check, we repeated the analyses using only commits referencing issue keys present in the Jira exports. These measures describe recorded development activity rather than actual hours worked, which the organization does not systematically record.

\paragraph{Focus group workshop}
To investigate explanations for the quantitative patterns, we conducted a focus group workshop on 28 April 2026 with eight participants from the two development teams: a senior agile coach (ID1), a lead engineer (ID2), a technical program manager (ID3), and five software engineers (ID4--ID8). The participants had joined the organization between 2005 and 2023 and had between 3 and 21 years of experience with agile methods. The workshop lasted approximately four and a half hours, including breaks, and was facilitated by the first four authors, with the remaining two authors participating as observers.

The workshop combined independent reflection with collective interpretation. Participants first reconstructed important organizational events and drew their perceptions of performance changes across the observation period, without having seen the quantitative findings. We subsequently presented the observed performance patterns and invited participants to discuss possible explanations, working in small groups at rotating flip-chart stations. The workshop was audio-recorded and transcribed locally using Whisper large-v3, after which the transcript was manually checked against the recording. The resulting material comprised the verified transcript, individual timelines and performance trajectories, a collective event map, survey responses, and flip-chart notes.

To address RQ2, we examined the workshop material in relation to the quantitative patterns. Before the workshop, we identified candidate explanations from the observed results, including changes in sprint cadence, work-item decomposition, meeting practices, coordination, and possible temporary adaptation effects. The analysis distinguished between participants' independently reconstructed timelines and their subsequent explanations of the quantitative findings. We compared the individual timelines and performance trajectories with the observed time-series patterns, then examined the discussion material to determine whether participants supported, qualified, or contradicted the candidate explanations. We also considered explanations introduced by participants that had not been anticipated in the initial analysis.

\subsection{Threats to Validity}
\label{sec:threats}
As with any study, our work is subject to limitations, which we discuss according to Runeson and H\"ost~\cite{Runeson.2009}.

\emph{Construct validity:} Our study examines delivery performance through issue-tracking measures, including throughput, lead time, and flow efficiency. Although these indicators provide objective records of development workflows, they do not directly measure the amount, quality, or business value of delivered software. Moreover, their meaning depends on how work is decomposed and recorded. This constitutes a central validity concern because the introduction of the 4DWW coincided with changes in work-item granularity and workflow configurations. We addressed these threats by comparing sub-task and story throughput, applying phase-consistent workflow status definitions, and conducting restricted project comparisons. Nevertheless, story size and complexity remain difficult to compare, and no available measure establishes equivalence in delivered functionality across periods.

A related limitation concerns the distinction between scheduled and actual working time. The organization formally reduced the working week from 40 to 32 hours, but individual working hours were not recorded. Thus, we cannot determine whether employees consistently worked fewer hours or whether some of the reduction was offset by additional work. Reviews, meetings, and planning work outside scheduled hours may remain invisible in repository timestamps, and Jira status durations represent elapsed time rather than actual effort.

\emph{Internal validity:} The principal threat to internal validity is the difficulty of attributing observed performance changes to the 4DWW. The intervention was introduced gradually, and the transition to reduced hours coincided with the COVID-19 pandemic and a shift to remote-first work. Subsequent changes in sprint cadence, tooling, organizational leadership, team composition, and the adoption of generative AI introduce further alternative explanations. The absence of a control group prevents us from separating the effects of the 4DWW from these concurrent developments, and the interrupted time-series analysis and sensitivity checks do not eliminate this limitation.

The focus group provides contextual evidence about organizational adaptations that may explain the quantitative findings, but participants' accounts are retrospective and potentially influenced by recall, social desirability, and their experiences with the 4DWW. To reduce the influence of our preliminary findings, participants reconstructed organizational events and perceived performance trajectories before being shown the quantitative results. However, subsequent discussions were explicitly informed by those results, and the participants may have had an interest in presenting the arrangement favorably. We therefore interpret their accounts as evidence of perceived mechanisms and organizational practices rather than independent confirmation of causal effects.

\emph{External validity:} Our findings originate from a single site within a geographically distributed software development department, where two agile teams maintain business-critical products. The organization adopted a flexible 32-hour 4DWW with an individually chosen non-working day and remote-first ways of working. The results should therefore not be assumed to apply to organizations with different products, co-location requirements, agile maturity, or different 4DWW arrangements, particularly compressed four-day schedules that retain the original number of weekly hours. We provide contextual information in Section~\ref{sec:context} to support the assessment of transferability.

\emph{Conclusion validity:} Our conclusions depend on the selection of performance indicators, observation periods, and statistical procedures. Weekly observations may exhibit autocorrelation, which we addressed by using Newey--West standard errors in the interrupted time-series analysis. Nevertheless, the estimated effects are sensitive to modeling choices, including the intervention breakpoints and the distinction between early and late post-intervention periods. The analysis also involves multiple performance indicators and comparisons, increasing the possibility of chance findings. We therefore interpret statistical results alongside descriptive patterns and sensitivity analyses rather than relying on significance tests alone. A nonsignificant difference does not establish equivalence. Our conclusions are thus limited to the observed patterns in the available measures, which are consistent with maintained delivery but do not demonstrate equivalent output or productivity.

\emph{Reliability:} The study combines data collected over several years from systems whose configurations and usage practices changed over time. These changes create a risk that different analytical decisions would produce different results. To support reproducibility, we documented data-cleaning procedures, metric definitions, and workflow status mappings. Workshop protocol, transcripts, images, and survey responses were also retained to provide an audit trail for qualitative interpretations. However, the underlying organizational data are not publicly available, limiting independent replication. Furthermore, some historical Jira issues were absent from the supplied exports, and the extent to which these missing records affect the findings cannot be fully established.

\section{Results}
\label{sec:results}
In this section, we answer our research questions. We first present the results for RQ1, before we cover the organizational and workflow mechanisms addressed by RQ2.

\subsection{Observed Effects on the Delivery Performance}
\begin{figure*}[!t]
    \centering
    \includegraphics[width=\textwidth]{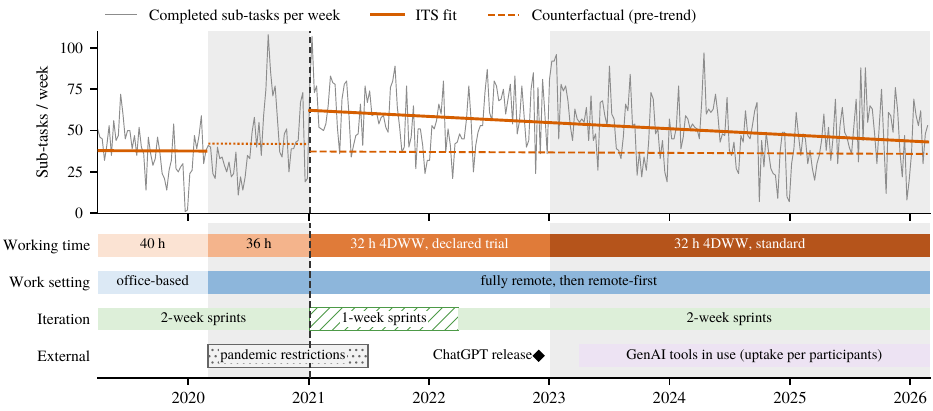}
    \caption{Weekly completed sub-tasks, descriptive interrupted time-series fit, and reported organizational changes. Transition remains in the model with its own indicator and is excluded from Pre--Post descriptive contrasts. The dashed line extrapolates the fitted baseline trend; it is not an identified causal counterfactual. Working-time bands show scheduled hours. The one-week sprint period (2021 to spring 2022) is based on a later organizational confirmation.}
    \label{fig:timeline}
\end{figure*}

We start by addressing our \textit{RQ1: How does the introduction of a 4DWW affect objective delivery performance in agile software development over short- and long-term horizons?} All values are phase summaries relative to Pre-intervention period, with aggregation and population stated per metric. Short term refers to Early Post, long term to Late Post periods. Fig.~\ref{fig:timeline} gives an overview of the findings along the study timeline.

\emph{Raw Throughput Following the Introduction}
Weekly sub-task throughput rose from 38.5 in Pre to 56.0 in Early Post ($+45\%$, Mann--Whitney $p<0.001$, Cliff's $\delta=0.63$) and was 48.0 in Late Post ($+25\%$). The ITS level change of $+24.9$ per week (Table~\ref{tab:its}) has an interval that includes zero under autocorrelation-robust errors. Shifting the breakpoint 26 weeks earlier to 6 July 2020, within Transition, also yields a sizeable estimate, but this date is not a clean pre-intervention placebo. Median weekly throughput was 6.0, 7.0, and 6.0 (Early Post versus Pre, $p=0.098$). In other words, we observe an increase in the number of completed work units (although diminishing over time), but no corresponding increase in delivered functionality. At the same time, the exploratory comparison of the first 52 weeks shows a median of 8.5 ($p=0.035$, not adjusted for autocorrelation or multiplicity). The conclusion therefore depends on the horizon and establishes neither equivalence nor unchanged delivered value.

\emph{Decomposition and Recorded Item-Level Durations}
Sub-tasks created per story rose from 5.68 to 6.85 in Early Post and 7.98 in Late Post. The median story points of completed stories fell from 2.0 to 1.0 in Early Post and returned to 2.0 in Late Post, which we use only as a supporting indicator of the short-term change. Median recorded active time per sub-task fell from 6.24\,h to 2.24\,h ($-64\%$, $p<0.001$). An illustrative proportional-splitting benchmark, which assumes unchanged work per story and inversely proportional item durations, yields 5.17\,h ($-17\%$). Calendar accumulation is a plausible contributor to this gap, because status times are calendar hours. The share of valid sub-tasks with positive active time and a cumulative active duration of at most eight hours rose from 53\% to 70\%, which does not establish shorter lead times or same-day completion. Counting only Monday--Friday hours between 07:00 and 20:00, and assuming that each sub-task's active time forms one continuous block ending at resolution, yields a decline of 60\%. This illustrative calculation ignores interruptions by waiting states, as status-transition timestamps are unavailable, and does not reconstruct actual working time. Our data do not allow a causal decomposition of the gap. Changed status labels alone are unlikely to explain it, as only 38 of 6,023 Early Post sub-tasks (0.6\%) carry review or testing time, but changed recording practices cannot be excluded. Our interpretation here is that the observed shift toward recording more sub-tasks relative to stories combined with the insights from the workshop suggests that this reflects finer task slicing.

\emph{Flow Efficiency: Raw versus Phase-Consistent}
Flow efficiency fell from 14.4\% to 9.1\% in Early Post and rose to 21.9\% in Late Post. However, improved flow efficiency does not provide robust evidence that survives further control over the metric. \emph{In Review} and \emph{In Testing} exist only in one team's later export and carry about 39\% of Late Post active time. Restricted to the status present in every phase, Late Post flow efficiency is 14.6\% ($+0.2$\,pp, $p=0.68$) or comparable with the pre-intervention. Across the earlier and later projects of the consistently tracked team, with an unchanged status set, it declines from 15.4\% to 11.5\% ($-3.9$\,pp, $p=0.007$) or lower than the pre-intervention. The same holds in business hours (20.1\%, 14.4\%, and 27.3\%; consistently tracked team 20.8\% to 16.6\%). In other words, the apparent long-term improvement depends on how active work is defined and which records are compared. Once we account for changes in workflow statuses, the improvement disappears.

\emph{System-Level Flow: WIP and Lead Time}
We found that lead times during the initial years of the 4DWW shortened, and then returned to the pre-intervention levels. Mean open sub-tasks at the end of the week were 40.3, 45.7, and 48.6 in Pre, Early Post, and Late Post (total difference of $+21\%$). Mean lead time by creation phase was 7.52, 5.70, and 7.09 days. Median lead time was 4.77, 1.98, and 2.93 days. Dividing time-integrated WIP by the departure rate over each exact phase gives 7.39, 5.73, and 7.10 days. However, finite-window boundary terms and different ticket-cohort definitions prevent an exact match with the mean lead times. In other words, we do not observe a sustained improvement in system-level flow, although the available evidence also does not establish a decrease attributable to the 4DWW either. This is evident in the ITS intervals for WIP and mean lead time that includes zero (Table~\ref{tab:its}).

\begin{table}[t]
\caption{Interrupted time-series estimates at the introduction (weekly series, Newey--West SE)}
\label{tab:its}
\centering
\footnotesize
\setlength{\tabcolsep}{4pt}
\begin{tabular}{@{}lrl@{}}
\toprule
Outcome & Level change [95\% CI] & Robust? \\
\midrule
Sub-task throughput / week & $+24.9$ [$-3.9$, $53.7$] & no (a) \\
Story throughput / week & $+4.8$ $[-1.1, 10.8]$ & \shortstack[l]{interval includes zero} \\
Flow efficiency, raw (pp) & $-23.3$ [$-46.7$, $0.2$] & no (b, c) \\
Flow efficiency, consistent (pp) & $-24.1$ [$-47.4$, $-0.8$] & decline \\
Open sub-tasks (WIP) & $-2.7$ $[-23.5, 18.2]$ & \shortstack[l]{interval includes zero} \\
Mean lead time (h) & $-74$ $[-293, 145]$ & \shortstack[l]{interval includes zero} \\
\bottomrule
\multicolumn{3}{@{}p{0.97\columnwidth}@{}}{\scriptsize No slope change is significant. (a) decomposition, (b) status set, (c) team composition, see Section~\ref{sec:disc-measurement}. A breakpoint 26 weeks before the introduction (6 July 2020, within Transition) also yields sizeable level estimates; it is not a clean Pre placebo. The estimates are descriptive, and non-significance is not evidence of equivalence.}
\end{tabular}
\end{table}

\emph{Working Patterns from Repository and Tracker Traces}
The commit and resolution timestamps provide no clear evidence of displacement into evenings or weekends, although they do not capture all work. Commits between 19:00 and 06:00 account for 2.0\%, 3.8\%, and 3.0\% of all cleaned commits in Pre, Early Post, and Late Post, weekend commits for 0.2\%, 0.4\%, and 0.6\%, and sub-task resolutions outside 06:00--19:00 for about 1\% in every phase. The weekday profile changed instead. The share of commits on Mondays and Fridays fell from 38\% to 34\% and 27\% ($\chi^2$, Pre versus Late Post, $p<0.001$), and that of sub-task resolutions from 36\% to 29\% ($p<0.001$). In author-weeks with at least three active weekdays, Friday was the most frequent commit-free weekday in every phase (about 32\% of cases in Early and Late Post), and Monday rose from 24\% to 30\%. We do not report commits or active days per person, because platform squash and merge commits rose from 27\% to 55\% of commits between Early and Late Post, so a commit is not a constant unit (Section~\ref{sec:threats}). The conclusion here is the absence of widespread compensation through additional recorded activity outside conventional working hours. 


\subsection{Organizational \& Workflow Mechanisms}
\label{sec:rq2}
\begin{table}[t]
\caption{Candidate mechanisms, associated quantitative patterns, and workshop outcome}
\label{tab:mechanisms}
\centering
\begin{tabular}{@{}p{2.6cm}p{2.6cm}p{2.3cm}@{}}
\toprule
Explanation & Quantitative pattern & Workshop account \\
\midrule
Shorter sprints (2\,w $\to$ 1\,w, temporary) & higher created sub-task/story ratio & reported; dates clarified after workshop \\
Finer task decomposition & lower recorded active time/sub-task & reported, with differing views on task comparability \\
Compressed meetings (planning about 4\,h $\to$ 1.5\,h) & not measured & participant estimate \\
Calendar restructuring and work handovers & not measured & reported \\
Work intensification & not measured by commit timing & perceived by all survey respondents to varying degrees; mixed causal attributions \\
\bottomrule
\end{tabular}
\end{table}

In the following, we address \textit{RQ2: Which organizational and workflow mechanisms explain the observed performance patterns and their persistence over time?} by examining the organizational and workflow changes identified in the quantitative analysis and in the participant workshop.

\emph{Meeting Compression and Calendar Restructuring}
Teams revealed that they sought to accommodate reduced working hours by reorganizing recurring meetings and coordination activities. Some meetings were reported to be eliminated, some shortened or restructured, to create longer periods of uninterrupted work. Participants reported, for example, that sprint planning fell from about four to about 1.5 hours. However, these changes were participant estimates rather than quantitative measures. Shorter, results-oriented meetings with clear responsibilities were intended to support more efficient information exchange and faster decisions. The teams also concentrated meetings in the middle of the week to preserve typical focus days. This arrangement aimed to separate intensive coordination from periods of focused work and handovers.

\emph{Sprint Length and Task Granularity}
In response to the 4DWW, both teams shortened their sprints from two weeks to one for more than one year and later returned to two weeks. This was said to be the excuse for finer decomposition of stories, which offers a plausible explanation for the rise in sub-tasks per story. That the ratio kept rising into Late Post (7.98) indicates that the finer granularity outlived the shorter cadence.

\emph{Autonomy, Flex-Day Handovers, and Task Transferability} Finer task decomposition have also served coordination across different working schedules.
Greater autonomy when working from home required greater flexibility in individual work planning and greater task independence. Flex-day handovers between team members further supported the allocation of focused work time. Participants independently identified both home-office autonomy and flex-day handovers as drivers of finer task slicing, because work items needed to be well documented, understandable, distinguishable, and readily transferable within the team. ID4 illustrated how the individually chosen off day shapes the size of an item: ``\textit{It is easier to say, I do just this part until Thursday evening, and then you can continue on Friday}''.

\emph{Work Intensification Attributed to Expectations, Not Hours}
During the workshop, we tested our assumption that the teams maintained their output by working harder within fewer hours. However, this was not confirmed. Participants reported pressure but did not attribute it to 4DWW: ``\textit{We feel pressure, but not because of the time. It is other reasons}'' (ID7). They named rising expectations, the push to adopt AI tools, and additional work that followed efficiency gains, and described the pressure as higher in coordination roles (engineering management, program management, agile coaching) than among engineers. This matches the repository data, in which evening and weekend activity remained at low level. It also shows that participants could reject an explanation we proposed rather than only confirm it.

\emph{Overlapping Organizational and Technological Changes}
Although workflow redesign best explains the changes in task granularity, other technological and organizational developments may have contributed to the remaining Late Post patterns. These overlapping factors limit the attribution of the observed changes to the 4DWW alone (Section~\ref{sec:threats}).

Taken together, our findings suggest that the organization accommodated the 4DWW through broader organizational redesign of how development work was planned, decomposed, and coordinated. These adaptations are consistent with the observed changes in sub-task throughput and work-item granularity. However, they also complicate the interpretation of delivery metrics. The teams changed not only how they worked, but also the units and workflow states through which their work was measured. Thus, while we observe continued delivery under the 32-hour arrangement, we cannot separate the contribution of the 4DWW from the broader organizational changes.

\section{Discussion}
\label{sec:discussion}

\subsection{Maintenance Rather Than Acceleration}
\label{sec:disc-reframing}
We studied performance of two agile teams in one software development department that introduced 4DWW and found that they managed to maintained delivery flow while reducing their scheduled working time from 40 to 32 hours and over the period of five years. This is thanks to substantial changes in how work was organized rather than simply an attempt to perform the same activities faster, which might have not been sustainable in the long term. Team members described reducing coordination overhead and making development tasks more independent and transferable across different working schedules. These adaptations may explain how delivery was sustained despite fewer scheduled working hours. 

Our longitudinal study extends existing evaluations of the 4DWW, which typically measure outcomes within months of the transition~\cite{Jahal.2024}. In fact, we provide evidence for the first two years, with initial workflow adaptations that led to teams being able to complete more sub-tasks with less recorded active time and a lower mean lead time, and an exploratory story-level gain in the first 52 weeks. This was complemented by observations from consequent three years, with further changes in the workflows, that resulted in mean lead time returning to its Pre level, and the apparent recovery of flow efficiency, caused by some of these changes. Together, we found that over the five years, the workflow adaptation persisted, whereas the initial performance gains did not.


Our findings qualify the results of previous studies on the 4DWW in software teams~\cite{Topp.2022,Neumann.2025,Neumann.2026}, which report perceived gains in productivity or concentration. An organization relying on its own dashboard would have seen the 45\% increase. It is possible that the perceived improvement and the count-based metric have the same origin, namely a larger number of smaller completed items. Our results do not allow conclusions about product quality, customer outcomes, or individual workload.

\subsection{Measurement Lessons: Three Sources of Illusory Gains}
\label{sec:disc-measurement}
Our first analysis of the Jira data suggested that the 4DWW had made the teams more productive. Three changes in what the metrics count, not in what the teams delivered, produced this impression. None of them is gaming in the sense of Kerr~\cite{Kerr.1975}: no target rewarded sub-task counts or flow efficiency, and the only performance tracking participants recalled was discontinued after about six months. The teams changed how they cut, tracked, and organized work for operational reasons, and the metrics recorded these changes faithfully.

\emph{Work-item decomposition.} Once items shrink, every sub-task count rises and every median duration falls without a corresponding change in delivered work. Reporting throughput at the story level, where the unit did not change, and comparing item-level durations with what re-slicing alone predicts exposed this effect.

\emph{Workflow status definitions.} Two statuses added in one team's later export carried about 39\% of Late Post active time, although the corresponding work had been done before under other statuses. The tracker recorded more of the same work as active. A phase-consistent status set removed the apparent long-term gain.

\emph{Team and project composition.} The pooled series does not describe a fixed population. The teams moved from separate Jira projects to a combined one and back, and the reorganization of 2024 and 2025 may have changed their membership. In the restricted comparison, flow efficiency fell where the pooled estimate rose. Because of the combined project, this control covers only Pre against Late Post and does not hold personnel constant.

Repository timestamps served as an additional cross-check. Neither decomposition nor the status scheme can move them, which allowed us to examine an aspect that flow metrics do not capture, namely whether recorded work shifted to the non-working day.

\subsection{Implications for Practice}
\label{sec:disc-practice}
Organizations that reduce scheduled working time at unchanged pay should examine whether delivery performance is maintained rather than whether it increases. We recommend defining the outcomes and the acceptable change before the introduction, for example that story throughput, mean lead time, and open work stay within their pre-introduction variation and that off-hours activity does not increase.

Workflow redesign changes not only the work itself but also how it is measured. Organizations should therefore document the dates of all changes to the status scheme and project structure, keep a team field that remains stable when projects are merged, and record changes in sprint length. Based on such records, a phase-consistent status set and a comparison within the same team can be created with little effort. In our case, we had to reconstruct the sprint dates from participant reports.

Metrics at the sub-task level should be reported together with the number of sub-tasks per story, and median lead time together with mean lead time. In our data, the median lead time decreased from 4.77 to 2.93 days between Pre and Late Post, while the mean and Little's law indicated an unchanged system. Dividing the baseline duration per item by the relative increase in items per story yields the value that re-slicing alone would predict. Only deviations from this value require further explanation.

In our study, commit and resolution timestamps indicated whether recorded work shifted to the non-working day, evenings, or weekends. Commit counts, however, were not suitable as an output measure, because the share of squash merges doubled.

A one-year evaluation of our case would have reported faster items and an exploratory gain at the story level. For a 4DWW with individually chosen off days, our case indicates that work items should be small and documented well enough for a colleague to continue them, that coordination can be concentrated in the middle of the week, and that planning meetings can be shortened. These practices were reported in a single case and do not guarantee maintained delivery in other organizations.

\vspace{2pt}
\noindent\fbox{\parbox{\dimexpr\columnwidth-2\fboxsep-2\fboxrule\relax}{\small
\textbf{Key takeaway.}
Organizations should evaluate a change in working time by examining whether delivery performance is maintained, using measurement checks defined in advance. In our case, the 45\% increase in sub-task throughput during the first two years coincided with a finer decomposition and did not lead to a robust increase in completed stories.
}}

\subsection{Implications for Research}
\label{sec:disc-research}
Previous research has shown that the assessment of a practice in software engineering depends on the chosen productivity metric~\cite{Forsgren.2021,Meyer.2014,Petersen.2011,Stray.2021}. Bao et al.~\cite{Bao.2022} reported the same for working from home. Our study adds that the assessment can also change within a single metric if work-item granularity or recording practices change at the same time as the intervention. Comparable definitional biases have been documented in repository mining~\cite{Herzig.2013,Bird.2009}, and multi-year lead-time comparisons~\cite{Sjoberg.2012} depend on stable definitions. We therefore suggest that studies using workflow metrics~\cite{Pham.2024} report the analyzed work-item level, the mapping of statuses to groups, and the dates of any changes. Studies that use commit timestamps to infer working times~\cite{Claes.2018} should report the share of squash merges, as a squash commit carries the merge date rather than the days on which the work was done.

Maintained output is the central proposition of a 4DWW. A non-significant difference, however, does not test this proposition. The intervals in our study are wide, and for mean lead time they include changes of several days in both directions. Reviews of the 4DWW literature report mixed findings on performance~\cite{Campbell.2023,Jahal.2024,Landwehr.2025}, which are subject to the same limitation. Evaluations of maintained output should therefore define an equivalence or non-inferiority margin before the analysis, based on a loss that is acceptable in the given context.

The ITS design fitted the data available in the organization but reached its limits in our study. Weekly counts are noisy, a breakpoint within Transition led to a shift of similar size, and the move to remote work coincided with the transition. As software organizations changed their working arrangements in the same years~\cite{Smite.2023}, other studies of working-time changes in this period face the same confounding factor. A staggered introduction across units would allow comparative designs. Our study also shows the value of combining different types of evidence. Item-level counts seemed to confirm the perceived gains reported in interview studies, while the traces alone could neither date the sprint changes nor explain the finer decomposition without the accounts of the participants.

\section{Conclusion \& Future Work}
\label{sec:conclusion}

In this paper, we studied the delivery performance of two agile, remote-first teams at Pied Piper over more than five years following the introduction of a 32-hour 4DWW. We observed a sustained increase in recorded sub-task throughput (+45\% in the short term and +25\% in the long term), but no corresponding sustained improvement in story throughput or system-level flow measures. 
These findings are consistent with continued delivery under reduced scheduled working hours, although they do not establish that equivalent functionality was delivered with fewer actual working hours.

Our findings also suggest that accommodating the 4DWW involved more than simply reducing working time. 
The teams described 
several adaptations to their workflows, including shorter meetings, reorganized coordination schedules, and finer task decomposition. In particular, smaller and better-defined work slices facilitated independent work and handovers between developers with different non-working days. While these adaptations affected how delivery performance was measured and may also have effected actual performance, they offer plausible explanations for how the organization accommodated reduced working hours.

Future work should investigate how organizational adaptations relate to delivery outcomes over both short and long periods, across different organizations and 4DWW models. Such studies would benefit from records of actual working time, and measures of software quality (defect, incident, and customer outcomes) to establish whether  maintained delivery flow also translates into maintained value. Replications with fixed off days, compressed schedules, and co-located teams could further establish which adaptations are effective in other contexts.

\section*{Data Availability}
A detailed description of our applied research design, including metric definitions are available at \cite{Schwarz.2026}. The raw data cannot be shared because they contain confidential organizational information.

\section*{Ethics Statement}
The organization agreed to the use of its anonymized development data and to the publication of the results. All workshop participants took part voluntarily and gave oral informed consent to participation, audio recording, and the publication of anonymized results. No formal ethics review was obtained, as institutional rules do not require review for this type of study. We anonymized the organization and all participants, report quotes only with participant IDs, and transcribed the recording locally. The raw issue-tracking and repository data remain with the organization.

\section*{Acknowledgments}
We thank the workshop participants and Pied Piper for their support. We used GenAI tools (Claude, Anthropic) to revise parts of the paper. The authors reviewed, edited, and verified all content and take full responsibility for the paper.

\bibliographystyle{IEEEtran}
\bibliography{references}

\end{document}